\documentclass[reprint,amsmath,amssymb,aps,prd,floatfix]{revtex4-2}

\usepackage{graphicx}
\graphicspath{{./}}
\usepackage{dcolumn}
\usepackage{bm}
\usepackage{booktabs}
\usepackage{CJKutf8}
\usepackage{tikz,xcolor}
\usepackage{hyperref}

\hypersetup{
  colorlinks=true,
  linkcolor=blue,
  urlcolor=blue,
  citecolor=blue,
  linktoc=all
}

\definecolor{lime}{HTML}{A6CE39}
\DeclareRobustCommand{\orcidicon}{%
  \begin{tikzpicture}
  \draw[lime, fill=lime] (0,0)
  circle [radius=0.16]
  node[white] {{\fontfamily{qag}\selectfont \tiny ID}};
  \draw[white, fill=white] (-0.0625,0.095)
  circle [radius=0.007];
  \end{tikzpicture}
  \hspace{-2mm}
}

\foreach \x in {A, ..., Z}{%
  \expandafter\xdef\csname orcid\x\endcsname{\noexpand\href{https://orcid.org/\csname orcidauthor\x\endcsname}{\noexpand\orcidicon}}
}

\begin{document}
\begin{CJK*}{UTF8}{gbsn}

\title{Population Constraints on Cosmological Coupling and Gas Accretion from Binary Black Hole Mergers in GWTC-5.0}
\author{Jie Wu (吴洁)\orcidA{}$^{1,2}$ }
\author{Mengfei Sun (孙孟飞)\orcidB{}$^{1,2}$ }
\author{Jin Li (李瑾)\orcidC{}$^{1,2,3}$ }
\email{cqujinli1983@cqu.edu.cn}
\affiliation{$^{1}$College of Physics, Chongqing University, Chongqing 401331, China}
\affiliation{$^{2}$Department of Physics and Chongqing Key Laboratory for Strongly Coupled Physics, Chongqing University, Chongqing 401331, China}
\affiliation{$^{3}$Institute of Advanced Interdisciplinary Studies, Chongqing University, Chongqing 401331, China}

\begin{abstract}
Cosmological coupling and gas accretion can both increase black hole masses.
In our model, cosmological coupling leaves the spin angular momentum unchanged, whereas gas accretion can change both mass and angular momentum.
We model the evolution of binary black holes from birth to merger and analyze 259 mergers selected from GWTC-5.0.
Our hierarchical Bayesian analysis uses the masses, spin magnitudes, and redshifts of the mergers and accounts for detection selection.
Including detections from O4a and O4b lowers the one-sided 95\% posterior upper limit on the cosmological coupling parameter $k$ from about 1.74 to about 0.48 relative to the first three observing runs.
The combined sample gives a posterior median of $k=0.22$ and a central 68\% credible interval from 0.09 to 0.37.
For GW231123, we separately estimate a lower bound on the total accreted gas rest mass, assuming $k=3$ and a minimum birth-to-merger interval of 50 Myr. For the fiducial waveform, the median bound drops from about $45\,M_\odot$ to zero when the birth mass cap per black hole increases from 70 to $150\,M_\odot$.
The merger data limit strong cosmological coupling in a model that allows gas accretion, although the fraction of binaries that accrete gas remains poorly constrained.
\end{abstract}
\maketitle
\end{CJK*}

\section{Introduction}

Gravitational waves (GWs) from binary black holes (BBHs) carry information about the masses and spins of the two components before merger~\cite{LVK2026GWTC5Catalog}. Population analyses use GW catalogs to characterize the spin distribution and to investigate how component spin magnitudes vary with mass~\cite{Abbott2023GWTC3Population,Pierra2024MassSpin}. The observed mass and spin distributions can reflect both black hole (BH) formation and the evolution that follows~\cite{Antonini2026PairInstability}. The evolution of the merger rate with redshift also probes the formation history, although its interpretation depends on the delay between formation and merger~\cite{FishbachKalogera2021Delay}. For example, two BHs born with different masses can have similar masses at merger if one gains more mass than the other. Inferring this growth therefore requires a model that connects the birth population to the merger masses and spins inferred from GWs.

Cosmological coupling offers one possible source of mass growth after birth. Under this hypothesis, the mass of a BH scales as a power of the cosmic scale factor, even without accretion~\cite{Farrah2023CosmologicalCoupling,Croker2021MassRedshift}. This coupling is a property of particular BH models rather than a necessary consequence of cosmic expansion~\cite{Cadoni2026RegularHorizons,GaurVisser2024FLRW}. For a given coupling parameter, the increase in BH mass depends on how much the Universe expands between birth and merger. In our model, cosmological coupling can increase the mass of a BH without changing its spin angular momentum~\cite{Ghodla2023CosmologicalCoupling}.

Gas accretion also adds mass to a BH but can change its spin angular momentum~\cite{Bardeen1970KerrAccretion,Thorne1974DiskAccretion}. Prograde accretion can increase the BH spin magnitude, while retrograde accretion can initially decrease it~\cite{LodatoPringle2006MisalignedDisks,McKernanFord2024AGNSpins}. Gas accretion in the disks of active galactic nuclei can affect the evolution of stellar-mass BHs and their binaries~\cite{McKernan2018AGNMergers,Tagawa2020AGNSpinEvolution}. Models of young, dense star clusters also predict that gas accretion can change BH masses and spins~\cite{Roupas2026ClusterSpinUp}. Comparable mass gains from cosmological coupling and accretion can therefore leave different spins at merger. A low spin alone does not rule out appreciable accretion, since the gas can also reduce the spin magnitude. The joint distribution of masses and spins can thus help distinguish growth histories that yield similar mass distributions.

\begin{figure*}[t]
    \centering
    \includegraphics[width=\textwidth]{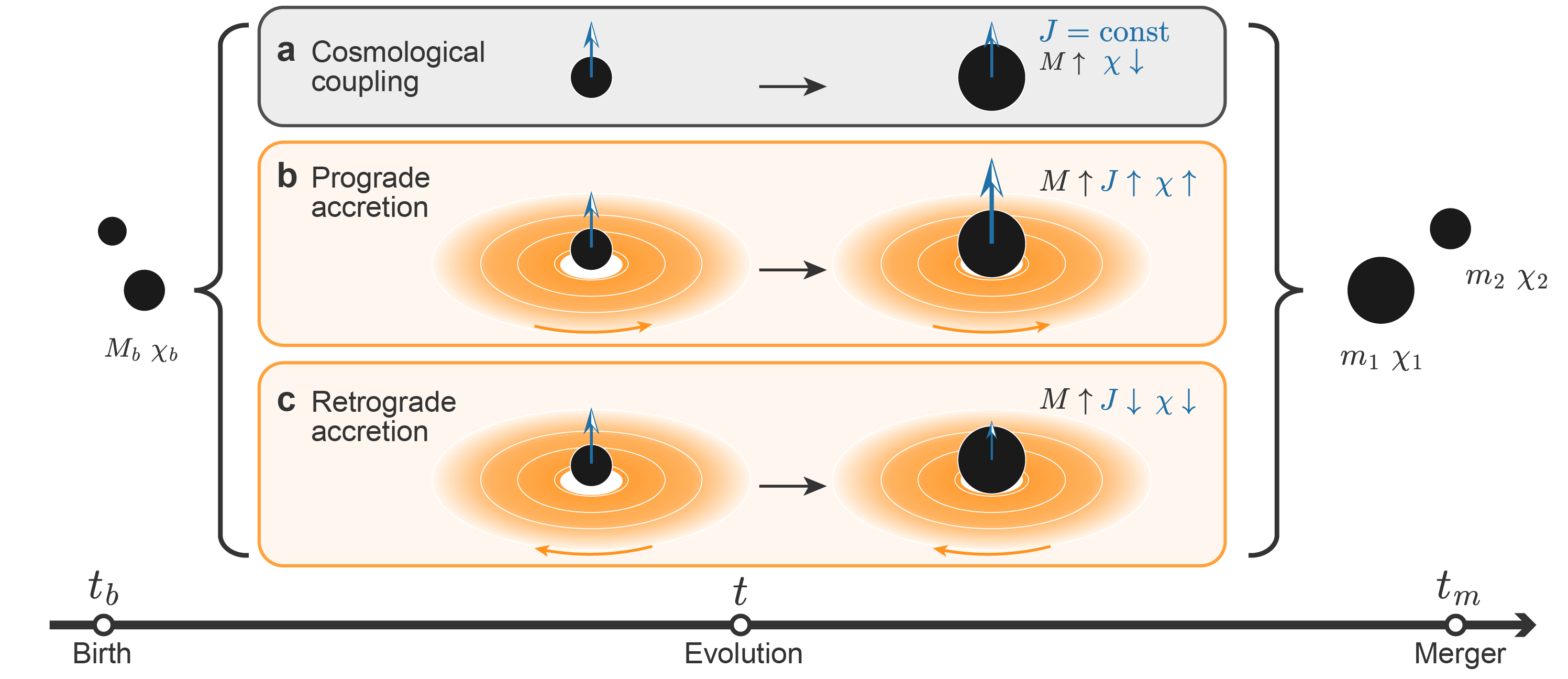}
    \caption{Schematic of BH mass and spin evolution from birth to binary merger. (a) shows positive cosmological coupling without accretion. (b) illustrates prograde accretion, while (c) shows the retrograde case. Circle sizes indicate BH masses. The blue arrows represent BH spin angular momentum, and the orange arrows indicate disk rotation.}
    \label{fig:evolution_schematic}
\end{figure*}

Previous studies have investigated cosmological coupling in several astrophysical settings. For merging BBHs, Croker~\textit{et~al.} modeled the effect of coupling on the mass and redshift distributions, whereas Amendola~\textit{et~al.} constrained it by testing whether the inferred birth masses fell below an assumed minimum~\cite{Croker2021MassRedshift,Amendola2024MinimumBirthMass}. Strong coupling has also been tested through its effects on BBH masses and merger rates~\cite{Ghodla2023CosmologicalCoupling}. Orbital mass functions constrain the masses of BH candidates in NGC 3201, providing a complementary test of cosmological coupling~\cite{Rodriguez2023NGC3201}. Pulsar timing offers another test if the companion is a cosmologically coupled BH~\cite{Croker2026PulsarTiming}. The mass budget of supermassive black holes has also been modeled with both accretion and cosmological coupling~\cite{Lacy2024SMBHAccretion}. Gao and Li included both processes in evolutionary models of low-mass X-ray binaries~\cite{GaoLi2023XrayBinaries}.

In a comparison of BBH formation channels, Berti~\textit{et~al.} found support for a positive correlation between mass and spin magnitude~\cite{Berti2026MassSpinChannels}. A population analysis of the Gravitational-Wave Transient Catalog (GWTC) found support for an accretion-driven subpopulation by testing a mass-spin relation predicted for BHs in gas-rich star clusters~\cite{Roupas2026GWTC5Accretion}. Bartos and Haiman took a complementary approach, fitting a mixture of spin distributions while keeping the reference distribution of primary mass, mass ratio, and redshift fixed~\cite{BartosHaiman2026HighSpin}. These studies illustrate how BH spins can inform models of gas accretion. Since both accretion and cosmological coupling can increase BH masses, spin measurements provide an additional way to assess how much growth can be attributed to cosmological coupling.

To connect the measured spins to the growth history, we follow the masses and spins of both BHs from birth to merger in a model that includes cosmological coupling and disk accretion. The model allows an initially retrograde spin to reverse and the BH that was lighter at birth to become the more massive component at merger. For individual events, the merger masses and spins set a lower bound on the accreted gas rest mass at a fixed coupling parameter. At the population level, we use the merger masses, spin magnitudes, and redshifts of 259 BBHs selected from GWTC-5.0~\cite{LVK2026GWTC5Population} in a hierarchical Bayesian analysis that accounts for detection selection. A comparison under the same population model shows that adding O4a and O4b to the first three observing runs tightens the upper limit on the coupling parameter.

This paper is organized as follows.
In Sec.~\ref{sec:evolution}, we model the evolution of BH masses and spins from birth to merger.
Section~\ref{sec:inference} describes the observational data, the calculation of accretion bounds, and the population inference.
We report lower bounds on the accreted gas rest mass and population constraints on cosmological coupling and accretion in Sec.~\ref{sec:results}.
Section~\ref{sec:discussion} summarizes our main findings.
Throughout this paper, we use geometrized units with $c=G=1$, where $c$ is the speed of light and $G$ is the gravitational constant.

\section{Mass and Spin Evolution}
\label{sec:evolution}

\begin{figure}[!ht]
    \centering
    \includegraphics[width=\columnwidth]{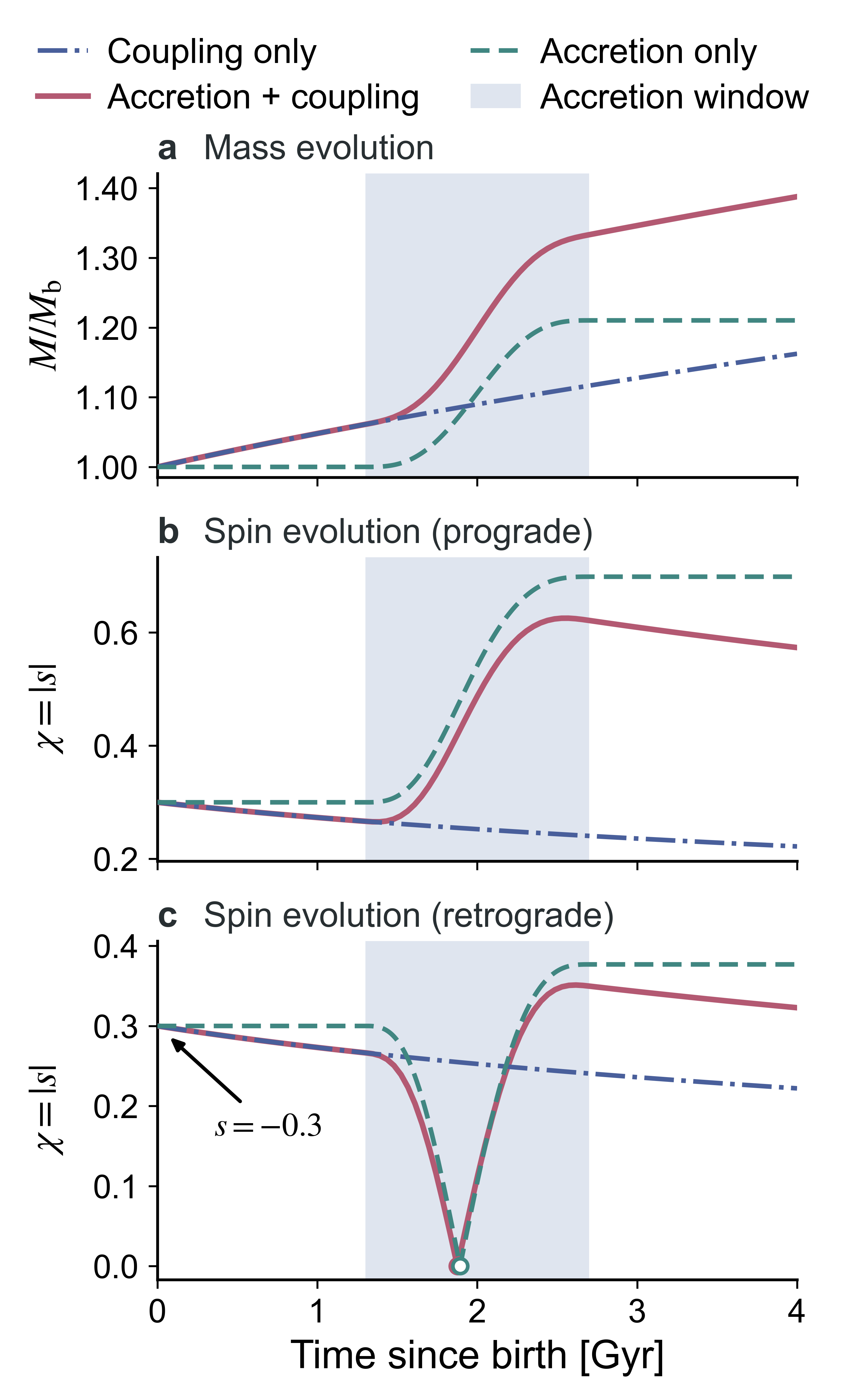}
    \caption{Evolution of the BH mass $M$ and spin magnitude $\chi$ with cosmological coupling alone, gas accretion alone, or both mechanisms. (a) shows $M/M_b$ for the initially prograde case. (b) shows $\chi$ for initially prograde accretion, while (c) shows $\chi$ for initially retrograde accretion, with open circles marking spin reversals. We set $M_b=30\,M_\odot$, $\chi_b=0.30$, $t_b=4\,\mathrm{Gyr}$, and $t_m=8\,\mathrm{Gyr}$. Tracks with cosmological coupling use $k=0.3$, and tracks with accretion use $\mu=0.23$. The shaded interval marks the accretion window, from $1.3$ to $2.7\,\mathrm{Gyr}$ after birth. These parameter values are chosen for illustration.}
    \label{fig:mass_spin_tracks}
\end{figure}

We evolve the mass $M$ and dimensionless spin magnitude $\chi$ of each BH from birth to merger, allowing for cosmological coupling and gas accretion. The schematic in Fig.~\ref{fig:evolution_schematic} summarizes the evolutionary scenarios. In Fig.~\ref{fig:mass_spin_tracks}, we compare the evolution under cosmological coupling alone, gas accretion alone, and both mechanisms combined. Both components evolve from a common effective birth time $t_b$ to the merger time $t_m$. For the adopted cosmology, the merger redshift $z$ determines $t_m$ through $a(t_m)=1/(1+z)$, where $a(t)$ is the cosmic scale factor normalized to $1$ today. The delay $t_m-t_b$ is specified independently of the binary’s orbital evolution~\cite{Amendola2024MinimumBirthMass}.

Without accretion, we describe cosmological coupling by the mass law $\dot M=kH(t)M$ with a constant cosmological coupling parameter $k\geq0$~\cite{Croker2021MassRedshift}. The Hubble rate is $H(t)=\dot a/a$, where an overdot denotes a derivative with respect to cosmic time. Subscripts $b$ and $m$ denote parameter values at birth and merger, respectively. The dimensionless spin magnitude is $\chi=J/M^2$, where $J=|\boldsymbol{J}|$ is the magnitude of the intrinsic spin angular momentum. We assume that cosmological coupling does not change $\boldsymbol{J}$ directly. The mass and spin magnitude then evolve as~\cite{Ghodla2023CosmologicalCoupling}
\begin{equation}
    M(t)=M_b\left[\frac{a(t)}{a_b}\right]^k,\quad
    \chi(t)=\chi_b\left[\frac{a(t)}{a_b}\right]^{-2k},
    \label{eq:coupling_evolution}
\end{equation}
where $a_b=a(t_b)$ is the scale factor at birth. For $k>0$, cosmological coupling increases $M$ at fixed $J$, as illustrated in Fig.~\ref{fig:evolution_schematic}~(a). In the numerical example, the tracks with cosmological coupling alone show an increase in $M$ in Fig.~\ref{fig:mass_spin_tracks}~(a) and a decrease in $\chi$ in (b) and (c).

For accreting BHs, we take the disk angular momentum axis $\hat{\boldsymbol n}$ to be fixed and the BH spin to be parallel or antiparallel to it. The signed spin is $s=(\boldsymbol{J}\cdot\hat{\boldsymbol n})/M^2$, with magnitude $\chi=|s|$. At birth, $s(t_b)=+\chi_b$ for prograde accretion and $s(t_b)=-\chi_b$ for retrograde accretion. These configurations are defined relative to the disk, not the binary orbit. Gas plunges from the innermost stable circular orbit (ISCO) of a thin equatorial disk. Each unit of gas rest mass carries energy $E(s)$ and angular momentum $M\ell(s)\hat{\boldsymbol n}$ into the BH. We neglect photon capture and magnetic torques. Adding these thin-disk contributions to the cosmological mass growth gives
\begin{equation}
\begin{aligned}
    \frac{\mathrm{d}M}{\mathrm{d}t}&=kH(t)M+E(s)\dot m_0,\\
    \frac{\mathrm{d}\boldsymbol{J}}{\mathrm{d}t}&=M\ell(s)\dot m_0\hat{\boldsymbol n},
\end{aligned}
    \label{eq:mass_angular_momentum_budget}
\end{equation}
where $\dot m_0\geq0$ is the rest-mass supply rate at the inner edge of the disk. The gas radiates binding energy on its way to the ISCO, so only a fraction $E(s)$ of the supplied rest mass is added to the BH mass.

The specific energy and dimensionless specific angular momentum at the Kerr ISCO are~\cite{BardeenPressTeukolsky1972}
\begin{equation}
\begin{aligned}
    E(s)&=\sqrt{1-\frac{2}{3r}},\\
    \ell(s)&=\frac{2}{3\sqrt{3}}\left(1+2\sqrt{3r-2}\right),
\end{aligned}
    \label{eq:isco_energy_angular_momentum}
\end{equation}
with the dimensionless ISCO radius given by
\begin{equation}
    r(s)=3+Z_2-\operatorname{sgn}(s)\sqrt{(3-Z_1)(3+Z_1+2Z_2)},
\end{equation}
where $Z_1=1+(1-s^2)^{1/3}[(1+s)^{1/3}+(1-s)^{1/3}]$ and $Z_2=\sqrt{3s^2+Z_1^2}$. The sign function $\operatorname{sgn}(s)$ equals $+1$, $0$, or $-1$ for positive, zero, or negative $s$, respectively. Thus $r=6$ at $s=0$, $r<6$ for prograde accretion, and $r>6$ for retrograde accretion. The gas carries angular momentum along $\hat{\boldsymbol n}$, so $\ell(s)$ remains positive even when the BH spin is retrograde ($s<0$).

Using the definition of $s$ and the mass and angular momentum evolution in Eq.~\eqref{eq:mass_angular_momentum_budget}, we obtain
\begin{equation}
    \frac{\mathrm{d}s}{\mathrm{d}t}=-2kH(t)s+\frac{\dot m_0}{M}\big[\ell(s)-2sE(s)\big].
    \label{eq:signed_spin_evolution}
\end{equation}
For $k>0$, cosmological coupling acts to dilute the spin magnitude $\chi$. Gas accretion changes both the mass and the angular momentum of the BH. The gas torque is parallel to the BH spin in prograde accretion and antiparallel to it in retrograde accretion, as illustrated in Fig.~\ref{fig:evolution_schematic}~(b) and~(c), respectively. Prograde gas accretion can increase $\chi$, as in Fig.~\ref{fig:mass_spin_tracks}~(b), although spin dilution from cosmological coupling can reduce this spin-up. During accretion, the signed spin in the accretion-only case evolves according to $\mathrm{d}s/\mathrm{d}\ln M=\ell/E-2s$ by Eq.~\eqref{eq:signed_spin_evolution}, recovering the thin-disk result for matter alone~\cite{Thorne1974DiskAccretion}.

During retrograde accretion, $J$ and $\chi$ gradually decrease while $s$ increases toward zero. If $s$ reaches zero while accretion is ongoing, $\dot s =2\sqrt{3}\,\dot m_0/M>0$, and the BH spin reverses. The spin magnitude $\chi$ then rises from zero, as shown in Fig.~\ref{fig:mass_spin_tracks}~(c). In the presence of cosmological coupling, $\chi$ increases only while spin-up from accretion exceeds spin dilution.

In our model, cosmological coupling acts from BH birth to merger, while gas accretion is confined to a single effective window. We assume a finite gas supply with total rest mass $\mu M_b$, where $\mu$ is the supply fraction relative to the component's birth mass. The accretion window lies within the interval from birth to merger, $t_b\leq t_1<t_2\leq t_m$. For a window of duration $\Delta t=t_2-t_1$, we adopt a smooth phenomenological profile for the supply rate,
\begin{equation}
    \dot m_0(t)=
    \begin{cases}
        \dfrac{2\mu M_b}{\Delta t}\sin^2\!\left[\dfrac{\pi(t-t_1)}{\Delta t}\right],
        & t_1\leq t\leq t_2,\\[3pt]
        0, & \text{otherwise}.
    \end{cases}
\end{equation}
The profile turns the gas supply on and off smoothly. It is normalized so that $\int \dot m_0(t)\,\mathrm{d}t=\mu M_b$. The same amount of gas can produce different BH mass gains for prograde and retrograde accretion. For $k>0$, cosmological coupling amplifies a given mass increment more if accretion adds it earlier. Outside the shaded window in Fig.~\ref{fig:mass_spin_tracks}, both $M$ and $\chi$ remain constant in the accretion-only case. With cosmological coupling, $M$ continues to grow and $\chi$ decreases outside the window.

To construct the merger parameters, we label the heavier and lighter components at birth as BH$_A$ and BH$_B$, respectively. The birth mass ratio is $q_b=M_{B,b}/M_{A,b}\leq1$. We define $g_i=M_i(t_m^-)/M_{i,b}$ as the growth factor of component $i=A,B$, evaluated just before merger. The merger masses are ordered as $m_1\geq m_2$, with corresponding spin magnitudes $\chi_1$ and $\chi_2$. At merger, the mass ratio in birth-label order is $R$, and the ratio in merger-mass order is $q=m_2/m_1$,
\begin{equation}
    R=q_b\frac{g_B}{g_A},\qquad q=\min(R,R^{-1}).
\end{equation}
With no accretion the common birth and merger times imply $g_A=g_B$, and cosmological coupling leaves $q=q_b$~\cite{Croker2021MassRedshift}. Accretion can change the ratio even for a shared supply fraction and window because the two components can have different $E(s)$. If $R>1$, BH$_B$ becomes the primary, and its spin magnitude is assigned to the primary along with its mass. We use the ordered mass and spin parameters and the input merger redshift $z$ to specify $(m_1,q,\chi_1,\chi_2,z)$ in Sec.~\ref{sec:inference}.

\section{Data and Methods}
\label{sec:inference}

\subsection{Data and Accretion Bounds}
\label{sec:event_data}

Our sample consists of the 259 BBH events selected for the LVK population analysis of GWTC-5.0~\cite{LVK2026GWTC5Population}. This BBH selection requires a false alarm rate (FAR) of at most $1\,\mathrm{yr}^{-1}$ in at least one search and both component masses to be at least $3\,M_\odot$ at $99\%$ credibility under the default parameter estimation (PE) priors. The first three observing runs, O1 through O3, contribute 69 events. The O4 sample contains 190 events from O4a and O4b.

\begin{figure}[!ht]
    \centering
    \includegraphics[width=\columnwidth]{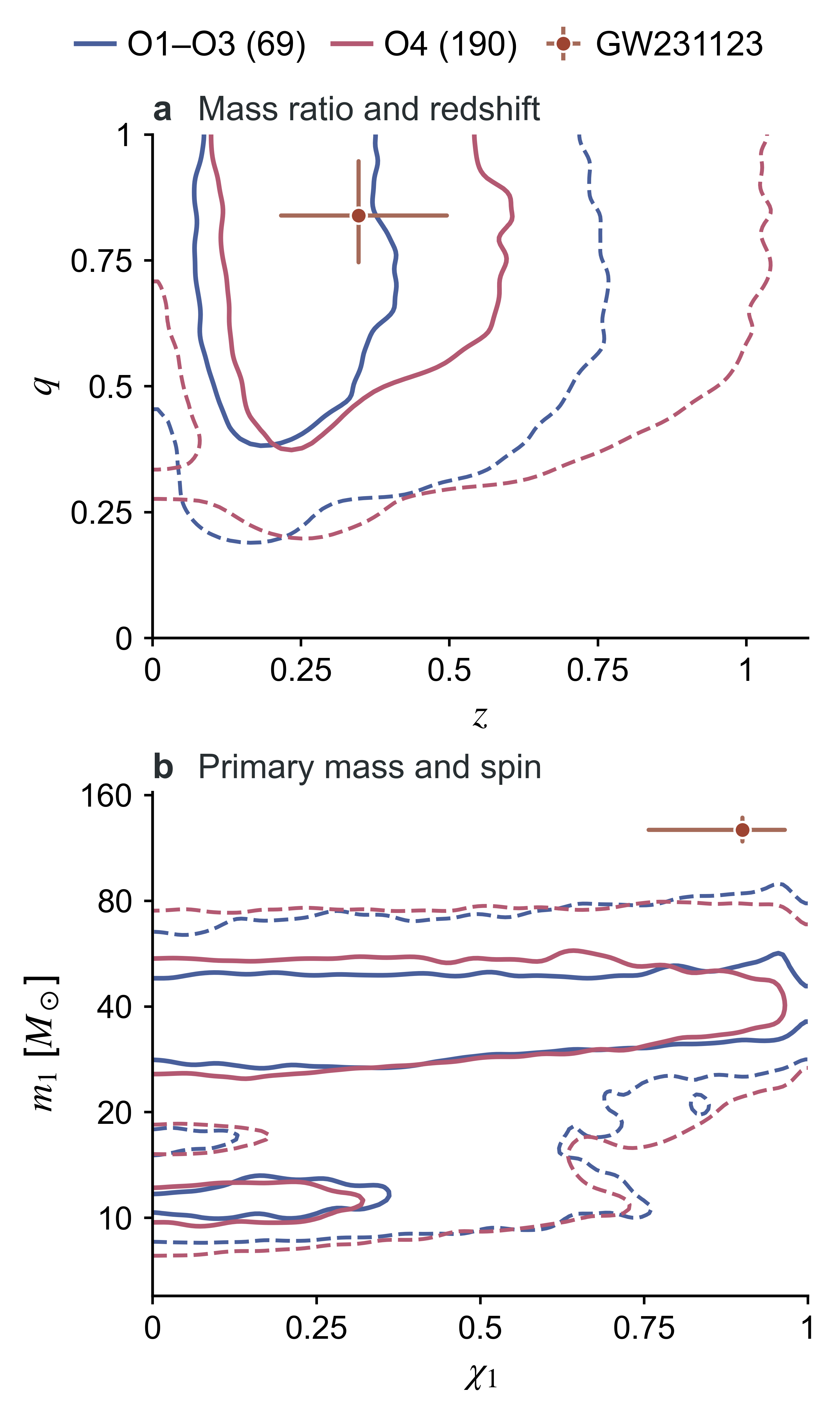}
    \caption{Joint PE distributions for the detected O1-O3 and O4 events. Each event is weighted equally, with no correction for selection effects. (a) shows mass ratio versus merger redshift. (b) shows primary mass versus primary spin magnitude. Solid and dashed contours enclose $50\%$ and $90\%$ of the probability for each sample, respectively. The point and error bars mark the medians and central $68\%$ credible intervals for GW231123.}
    \label{fig:lvk_catalog}
\end{figure}

We use the public joint PE samples and adopt a spatially flat $\Lambda$CDM cosmology with a Hubble constant of $H_0=67.9\,\mathrm{km\,s^{-1}\,Mpc^{-1}}$ and a matter density parameter of $\Omega_m=0.3065$~\cite{Ade2016PlanckCosmology}. When the PE samples give luminosity distances and detector-frame masses, we infer the merger redshifts from the distances and convert the masses to the source frame. Figure~\ref{fig:lvk_catalog} compares the inferred merger properties of the O1-O3 and O4 samples. The O4 sample extends to higher redshifts, while the two samples have similar joint distributions of primary mass and primary spin magnitude. GW231123 stands out for its much higher primary mass and high inferred primary spin magnitude.

\begin{table}[!ht]
    \caption{Event numbers and waveform models used in the population likelihood.}
    \label{tab:event_waveforms}
    \centering
    \renewcommand{\arraystretch}{1.35}
    \begin{tabular*}{\columnwidth}{@{\extracolsep{\fill}}lcl@{}}
        \toprule
        Data set & Number & Waveform model \\
        \midrule
        O1  & 3   & IMRPhenomXPHM \\
        O2  & 7   & IMRPhenomXPHM \\
        O3a & 36  & IMRPhenomXPHM \\
        O3b & 23  & IMRPhenomXPHM \\
        O4a & 86  & NRSur7dq4 (45) \\
            &     & IMRPhenomXPHM-SpinTaylor (41) \\
        O4b & 104 & NRSur7dq4 (60) \\
            &     & IMRPhenomXPHM-SpinTaylor (44) \\
        \bottomrule
    \end{tabular*}
\end{table}

For each event, we use a single set of PE posterior samples in the population likelihood. The O1-O3 analysis uses the public posterior samples obtained with IMRPhenomXPHM~\cite{Pratten2021IMRPhenomXPHM}.
For O4, we prefer the numerical relativity surrogate NRSur7dq4 when available~\cite{Varma2019NRSur7dq4}. For the remaining O4 events, the analysis uses the IMRPhenomXPHM-SpinTaylor posterior samples~\cite{Colleoni2025SpinTaylor,LVK2026GWTC5Population}. Table~\ref{tab:event_waveforms} summarizes the waveform choices. For each set of posterior samples, we use the corresponding PE prior, including any cosmological reweighting used to produce those samples. Joint posterior samples are selected uniformly without replacement. The finite number of posterior samples introduces Monte Carlo uncertainty in the likelihood~\cite{TalbotGolomb2023LikelihoodUncertainty}. Based on a preliminary test with 512 samples per event, the population likelihood uses 2048 samples for the five O4 events that contribute most to the estimated Monte Carlo variance and 512 for all other events.

To account for detection selection effects, we use the publicly released LVK injections~\cite{LVK2026GWTC5CumulativeSensitivity,LVK2026GWTC5O4Sensitivity}. For O1 and O2, injections are counted as detected if their estimated network signal-to-noise ratio exceeds 10. This semianalytic approximation does not account for detector duty cycles. For O3 and O4, we use the injection recovery results and count an injection as detected if at least one search reports a FAR below $1\,\mathrm{yr}^{-1}$. The injection calculation does not reproduce the posterior-based BBH mass cut applied to the observed events.

The masses and spins at merger can place a lower bound on the gas rest mass accreted by a binary. To obtain this bound, we set $k=3$, require at least $\Delta=50\,\mathrm{Myr}$ between birth and merger, and impose a hard upper limit $M_b^{\max}$ on the birth mass of each BH. The minimum mass growth factor from coupling alone is $g_{\Delta}=[a(t_m)/a(t_m-\Delta)]^3$. We define $u=J/m_i^2$, where $m_i$ is the merger mass of the BH. The denominator stays fixed throughout the evolution, so $u$ changes only when $J$ changes. Cosmological coupling alone gives a minimum merger mass of $g_{\Delta}M_{i,b}$, so $M_{i,b}\leq m_i/g_{\Delta}$ whether or not the BH accretes gas. The imposed cap $M_b^{\max}$ provides a second upper limit on the birth mass. Applying the Kerr bound $J_{i,b}\leq M_{i,b}^2$ gives the upper bound $u_i^{\max}$ on $u$ at birth,
\begin{equation}
    u_i^{\max} = \min\!\left[\left(\frac{M_b^{\max}}{m_i}\right)^2,g_{\Delta}^{-2}\right].
    \label{eq:birth_angular_momentum_bound}
\end{equation}

Since cosmological coupling leaves $J$ unchanged, accretion must supply additional angular momentum if the merger value $u=\chi_i$ exceeds the birth upper bound $u_i^{\max}$. An increase in $J$ requires prograde accretion, for which the dimensionless specific angular momentum $\ell_+$ in Eq.~\eqref{eq:isco_energy_angular_momentum} decreases with spin. Since $M\leq m_i$ and $\chi=J/M^2\geq u$, the angular momentum added per unit gas rest mass satisfies $M\ell_+(\chi)\leq m_i\ell_+(u)$. For prograde accretion, Eq.~\eqref{eq:mass_angular_momentum_budget} gives $\mathrm{d}J=M\ell_+(\chi)\,\mathrm{d}m_0$. Using $\mathrm{d}J=m_i^2\,\mathrm{d}u$ and the upper bound on $M\ell_+(\chi)$ gives $m_i\,\mathrm{d}u/\ell_+(u)\leq\mathrm{d}m_0$. When $\chi_i>u_i^{\max}$, integrating from the birth upper bound $u_i^{\max}$ to the merger value $\chi_i$ gives a lower bound on the gas rest mass accreted by that BH. Otherwise, its contribution to the bound is zero. Summing over both BHs gives the total lower bound $S$,
\begin{equation}
    S = \sum_{i=1}^2 m_i\int_{u_i^{\max}}^{\max(u_i^{\max},\chi_i)}
            \frac{\mathrm{d}u}{\ell_+(u)}.
    \label{eq:gas_bound}
\end{equation}
The bound $S$ is evaluated separately for each binary at fixed $k$. The population analysis in the next subsection instead infers $k$ from the full sample.

\subsection{Population Model and Inference}
\label{sec:population_likelihood}

The population model starts with a joint density $p_b(\bm{\theta}_b)$ for the masses and spins at birth. Its variables are $\bm{\theta}_b=(m_b,q_b,\chi_{A,b},\chi_{B,b})$, where $m_b=M_{A,b}$ is the primary birth mass, $q_b$ is the birth mass ratio, and $\chi_{A,b}$ and $\chi_{B,b}$ are the birth spin magnitudes. The primary birth mass density $p_m$ combines a power-law component $p_{\mathrm{p}}$ and a Gaussian peak $p_{\mathrm{g}}$, adapting the power-law-plus-peak model of Ref.~\cite{TalbotThrane2018MassSpectrum}
\begin{equation}
    p_m(m_b)=0.9\,p_{\mathrm{p}}(m_b)+0.1\,p_{\mathrm{g}}(m_b).
    \label{eq:birth_primary_mass}
\end{equation}
The power-law component and the Gaussian peak share a factor $W(m_b)$ that suppresses both densities near the low and high ends of the mass range. Their densities are given by
\begin{equation}
    \begin{aligned}
        p_{\mathrm{p}}(m_b)&\propto W(m_b)m_b^{-\alpha},\\
        p_{\mathrm{g}}(m_b)&\propto W(m_b)\exp\!\left[-\frac{(m_b-P)^2}{2\sigma^2}\right].
    \end{aligned}
\end{equation}
The factor $W(m_b)$ is given by
\begin{equation}
    W(m_b)=\frac{1-\exp[-((m_b-5\,M_\odot)/(2\,M_\odot))^2]}
                    {1+\exp[(m_b-U)/(5\,M_\odot)]},
    \label{eq:birth_taper}
\end{equation}
where the low-mass turn-on starts at $5\,M_\odot$ with a scale of $2\,M_\odot$. The high-mass factor falls to one half at $m_b=U$ with a scale of $5\,M_\odot$. Both densities are normalized separately on $5\,M_\odot\leq m_b\leq150\,M_\odot$ and vanish outside this range. The power-law index is $\alpha$, and the Gaussian has center $P$ and width $\sigma=5\,M_\odot$. The birth mass density can remain nonzero above $U$, whereas the calculation of $S$ imposes a hard birth mass limit $M_b^{\max}$.

To complete the birth model, we specify the mass ratio distribution at fixed $m_b$ and a common distribution for the two birth spin magnitudes,
\begin{equation}
    \label{eq:birth_ratio_spin}
    \begin{gathered}
        p(q_b\mid m_b)\propto q_b,\\
        p_\chi(\chi_b)\propto\mathrm{Beta}\!\left(\chi_b;8\mu_\chi,8(1-\mu_\chi)\right),
    \end{gathered}
\end{equation}
where the beta density is evaluated at $\chi_b$ and its two shape parameters are $8\mu_\chi$ and $8(1-\mu_\chi)$. The parameter $\mu_\chi$ is the mean of the beta distribution before truncation. We normalize $p(q_b\mid m_b)$ on $5\,M_\odot/m_b\leq q_b\leq1$ and $p_\chi$ on $10^{-6}\leq\chi_b\leq0.95$. The two birth spin magnitudes are independent of each other and of the masses. Combining the densities in Eqs.~\eqref{eq:birth_primary_mass} to \eqref{eq:birth_ratio_spin} gives the joint birth density
\begin{equation}
    p_b(\bm{\theta}_b)=p_m(m_b)p(q_b\mid m_b)p_\chi(\chi_{A,b})p_\chi(\chi_{B,b}).
\end{equation}

To connect the birth distribution to the merger population, we specify the relative birth rate $a_b^{-\zeta}$ and the distribution of the delay $\tau=t_m-t_b$ between birth and merger. The delay density takes a power-law form~\cite{FishbachKalogera2021Delay},
\begin{equation}
    p_\tau(\tau)\propto\tau^{-\gamma},
\end{equation}
where $a_b=a(t_b)$, $\zeta$ controls the formation-rate evolution, and $\gamma$ is the delay index. We normalize the delay density over the interval from $\tau_-=0.1\,\mathrm{Gyr}$ to $\tau_+=5\,\mathrm{Gyr}$. Only BHs born at least $1\,\mathrm{Gyr}$ after the Big Bang are included, so the upper integration limit is $\tau_{\max}(z)=\min(\tau_+,t_m-1\,\mathrm{Gyr})$. The age cut restricts the integration range but leaves the normalization of the delay density unchanged.

During this delay, binaries can evolve with or without gas accretion. For each accreting binary, we assign both BHs the same accretion window and gas supply fraction $\mu$. The window is equally likely to span either $15\%$ to $35\%$ or $65\%$ to $85\%$ of the delay. The shared gas supply fraction $\mu$ is sampled from a log-uniform distribution between $0.01$ and $0.12$. For each BH, the supplied gas rest mass is the product of $\mu$ and its birth mass.

The birth parameters and a shared history determine the merger parameters through Sec.~\ref{sec:evolution}. We denote the four merger parameters by $\bm{\theta}_m=(m_1,q,\chi_1,\chi_2)$ and the predicted parameters for a history in branch $\mathcal B$ by $\bm{\theta}_{m,\mathcal B}$. The branch index is $\mathcal B\in\{0,++,+-,-+,--\}$, where $0$ denotes the nonaccreting channel and the other four indices denote accreting branches. The first sign refers to BH $A$ and the second to BH $B$. The signs $+$ and $-$ denote prograde and retrograde orientations relative to the accreting gas, respectively. After evolution, the masses and their associated spins are ordered by merger mass. We integrate over the delay distribution weighted by the birth rate~\cite{VanSon2022MergerRate}. For each branch, the differential merger-rate density per unit overall rate amplitude in the source frame is
\begin{equation}
    \begin{gathered}
    r_{\mathcal B}(\bm{\theta}_m,z)
      =\int_{\tau_-}^{\tau_{\max}(z)} p_\tau(\tau)a_b^{-\zeta}\\
      \times\biggl[\int p_b(\bm{\theta}_b)
      \left\langle\delta^{(4)}\!\left(\bm{\theta}_m-\bm{\theta}_{m,\mathcal B}\right)\right\rangle_{\mathcal B}
      \,\mathrm{d}^4\bm{\theta}_b\biggr]\,\mathrm{d}\tau,
    \end{gathered}
    \label{eq:branch_merger_rate}
\end{equation}
where the four-dimensional Dirac delta restricts the integral to binaries that evolve to the specified merger parameters. The average $\langle\cdot\rangle_{\mathcal B}$ is over the shared accretion window and gas supply fraction for accreting branches and is omitted for $\mathcal B=0$. The rate vanishes if $\tau_{\max}(z)\leq\tau_-$. To evaluate the density at the PE and injection parameters, we fix the history and invert the evolution map to recover the corresponding birth configurations. Each solution is weighted by the reciprocal of the absolute Jacobian determinant of the forward map. The integration over histories is then evaluated by quadrature.

Following a mixture approach for formation channels~\cite{Zevin2021FormationChannels}, we assign fractions $f$ and $1-f$ to accreting and nonaccreting binaries, respectively. In the accreting channel, each BH starts with a retrograde spin with probability $\rho$, independently of its companion. The weighted sum of the branch densities gives the source-frame merger rate shape $r_m$
\begin{equation}
    \begin{aligned}
       r_m={}&(1-f)r_0+f\big[(1-\rho)^2r_{++}\\
         &+\rho(1-\rho)(r_{+-}+r_{-+})+\rho^2r_{--}\big].
    \end{aligned}
    \label{eq:merger_rate_mixture}
\end{equation}
We denote the primary and secondary spin tilts relative to the binary orbital angular momentum by $\vartheta_1$ and $\vartheta_2$, respectively. For the PE samples and injections, these angles are evaluated at the reference frequency of each data product. We assume independent, isotropic orientations relative to the orbit, so both tilt cosines are uniform on $[-1,1]$. Using $\bm{\theta}=(\bm{\theta}_m,z,\cos\vartheta_1,\cos\vartheta_2)$, we write the observer-frame merger rate per unit rate amplitude as~\cite{LVK2026GWTC5Population}
\begin{equation}
    r_{\rm o}(\bm{\theta}\mid\Lambda,f)
    \equiv\frac{1}{\mathcal R}
      \frac{\mathrm{d}N_{\rm m}}{\mathrm{d}t_{\rm o}\,\mathrm{d}\bm{\theta}}
    =\frac{r_m(\bm{\theta}_m,z\mid\Lambda,f)}{4(1+z)}
      \frac{\mathrm{d}V_c}{\mathrm{d}z},
\end{equation}
where $N_{\rm m}$ is the expected number of mergers before selection, $t_{\rm o}$ is observer time, and $\mathcal R$ is the overall rate amplitude shared by all observing periods. The all-sky comoving volume element $\mathrm{d}V_c/\mathrm{d}z$ converts the rate per unit volume to a rate per unit redshift, and $1/(1+z)$ converts source time to observer time. The factor $1/4$ is the joint density of the two independent tilt cosines, each with density $1/2$. The vector $\Lambda=(k,U,P,\alpha,\mu_\chi,\zeta,\gamma,\rho)$ collects the remaining population parameters. Table~\ref{tab:population_priors} summarizes the hyperparameters and their prior distributions.

\begin{table}[!ht]
    \caption{Prior distributions of the population hyperparameters. The prior for $U$ is uniform over the listed interval conditional on $P$. The other priors are independent and uniform over their listed intervals.}
    \label{tab:population_priors}
    \centering
    \renewcommand{\arraystretch}{1.35}
    \begin{tabular*}{\columnwidth}{@{\extracolsep{\fill}}llc@{}}
        \toprule
        Parameter & Description & Prior interval \\
        \midrule
        $k$ & Cosmological coupling parameter & $[0,3]$ \\
        $P$ [$M_\odot$] & Gaussian peak center & $[10,60]$ \\
        $U$ [$M_\odot$] & High-mass taper midpoint & $[P,140]$ \\
        $\alpha$ & Power-law index & $[0,5]$ \\
        $\mu_\chi$ & Mean spin before truncation & $[0.01,0.95]$ \\
        $\zeta$ & Formation-rate evolution index & $[-2,4]$ \\
        $\gamma$ & Delay index & $[0,2]$ \\
        $\rho$ & Initial retrograde probability & $[0,1]$ \\
        $f$ & Accreting binary fraction & $[0,1]$ \\
        \bottomrule
    \end{tabular*}
\end{table}

For the $i$-th event with data $d_i$, we weight the likelihood by the observer-frame merger rate and integrate over the binary parameters. The resulting integral, normalized by the evidence from the original PE analysis, defines $L_i$. We estimate $L_i$ from the joint PE posterior samples~\cite{MandelFarrGair2019Selection},
\begin{equation}
    L_i(d_i\mid\Lambda,f)\simeq\frac{1}{N_i}\sum_{j=1}^{N_i}\frac{r_{\rm o}(\bm{\theta}_{ij}\mid\Lambda,f)}{\pi_i(\bm{\theta}_{ij})} ,
    \label{eq:population_event}
\end{equation}
where $\pi_i$ is the effective PE prior of the adopted release. The factor $1/\pi_i$ cancels the prior factor in the PE posterior density. For the $i$-th event, $N_i$ is the number of retained equally weighted joint PE posterior samples, and $\bm{\theta}_{ij}$ is the parameter vector of sample $j$.

The exposure $A_\nu$ accounts for selection effects and gives the expected number of detections per unit rate amplitude in observing period $\nu$. We estimate it by importance reweighting the recovered injections~\cite{Essick2025O4Injections},
\begin{equation}
    A_\nu\simeq\sum_{n\in\mathcal F_\nu}
       \frac{T_{c(n)}}{N_{\mathrm{gen},c(n)}}\,
       \frac{\omega_{n}}{\eta_{n}}\,
       \frac{r_{\rm o}(\bm{\theta}_{n}\mid\Lambda,f)}{p_{\mathrm{inj},c(n)}(\bm{\theta}_{n})} ,
    \label{eq:population_exposure}
\end{equation}
where $\mathcal F_\nu$ contains the injections retained in period $\nu$ after applying the detection thresholds in Sec.~\ref{sec:event_data}, and $\bm{\theta}_n$ is the parameter vector of the $n$-th injection. The normalization uses the analysis time $T_{c(n)}$ and total number of generated injections $N_{\mathrm{gen},c(n)}$ for the campaign $c(n)$ to which the injection belongs. If a campaign spans multiple periods, the same campaign normalization is used for each period, but the sum includes only injections from that period. The injection density $p_{\mathrm{inj},c(n)}$ and the population rate are expressed in the same coordinates and use the same angular conventions. The factor $\omega_n/\eta_n$ combines the published mixture weight $\omega_n$ with a correction for the retention probability $\eta_n$. We retain 16,384 injections for O1-O3 from the cumulative release and 65,536 for O4 from the dedicated O4 release~\cite{LVK2026GWTC5CumulativeSensitivity,LVK2026GWTC5O4Sensitivity}.

Summing the exposures across observing periods gives a total expected detection count of $\mathcal R\sum_\nu A_\nu$. At fixed $f$, we marginalize the catalog likelihood over the common rate amplitude with $p(\mathcal R)\propto1/\mathcal R$ for $\mathcal R>0$~\cite{MandelFarrGair2019Selection}. The accreting fraction $f$ is shared by the entire catalog, so it is marginalized only after combining all events and observing periods,
\begin{equation}
    \begin{aligned}
    \mathcal L(\Lambda,f)&\propto
      \frac{\mathop{\prod}\limits_{i=1}^{N} L_i(d_i\mid{}\Lambda,f)}
           {[\mathop{\sum}\limits_{\nu} A_\nu(\Lambda,f)]^{N}},\\
    \mathcal L(\Lambda)&=\int_0^1\mathcal L(\Lambda,f)p(f)\,\mathrm{d}f ,
    \end{aligned}
    \label{eq:population_likelihood}
\end{equation}
where $N$ is the number of events in the catalog, as listed in Table~\ref{tab:event_waveforms}. The event likelihoods and exposures are interpolated in log space using 12 fixed values of $k$, and the integral over $f$ is evaluated with 96-point Gauss-Legendre quadrature. Table~\ref{tab:population_priors} lists the priors on $\Lambda$ and $f$. For each data set, we sample the hyperparameter posterior proportional to $p(\Lambda)\mathcal L(\Lambda)$ using four independent Metropolis-Hastings chains~\cite{Hastings1970Sampling}. The channel and branch fractions are estimated from 32 retained states per chain. At each state, we integrate over the conditional posterior of $f$ using 192-point Gauss-Legendre quadrature.

\section{Results}
\label{sec:results}

\subsection{Lower Bounds on Accretion}
\label{sec:event_results}

For a given birth mass limit and coupling scenario, the masses and spins at merger can constrain the minimum amount of gas accreted by a binary. GW231123 stands out in Fig.~\ref{fig:lvk_catalog}~(b) for its combination of high primary mass and high primary spin magnitude~\cite{LVK2025GW231123}. Gas accretion in young star clusters has been proposed as an explanation for the large masses and spins inferred for this event~\cite{Roupas2026GW231123Accretion}. We evaluate the accretion bound for GW231123 at $k=3$ with a minimum birth-to-merger interval of $\Delta=50\,\mathrm{Myr}$. Applying Eqs.~\eqref{eq:birth_angular_momentum_bound} and \eqref{eq:gas_bound} to each joint PE sample gives a lower bound $S_j$ on the total gas rest mass accreted by the two components. The posterior probability that $S$ exceeds a threshold $S_{\mathrm{thr}}$ is
\begin{equation}
    \Pr(S>S_{\mathrm{thr}})\simeq\frac{\sum_{j:S_j>S_{\mathrm{thr}}}w_j}{\sum_j w_j},
    \label{eq:gas_bound_exceedance}
\end{equation}
where $w_j$ is the posterior weight of sample $j$ in the adopted PE release.

\begin{figure}[!ht]
    \centering
    \includegraphics[width=\columnwidth]{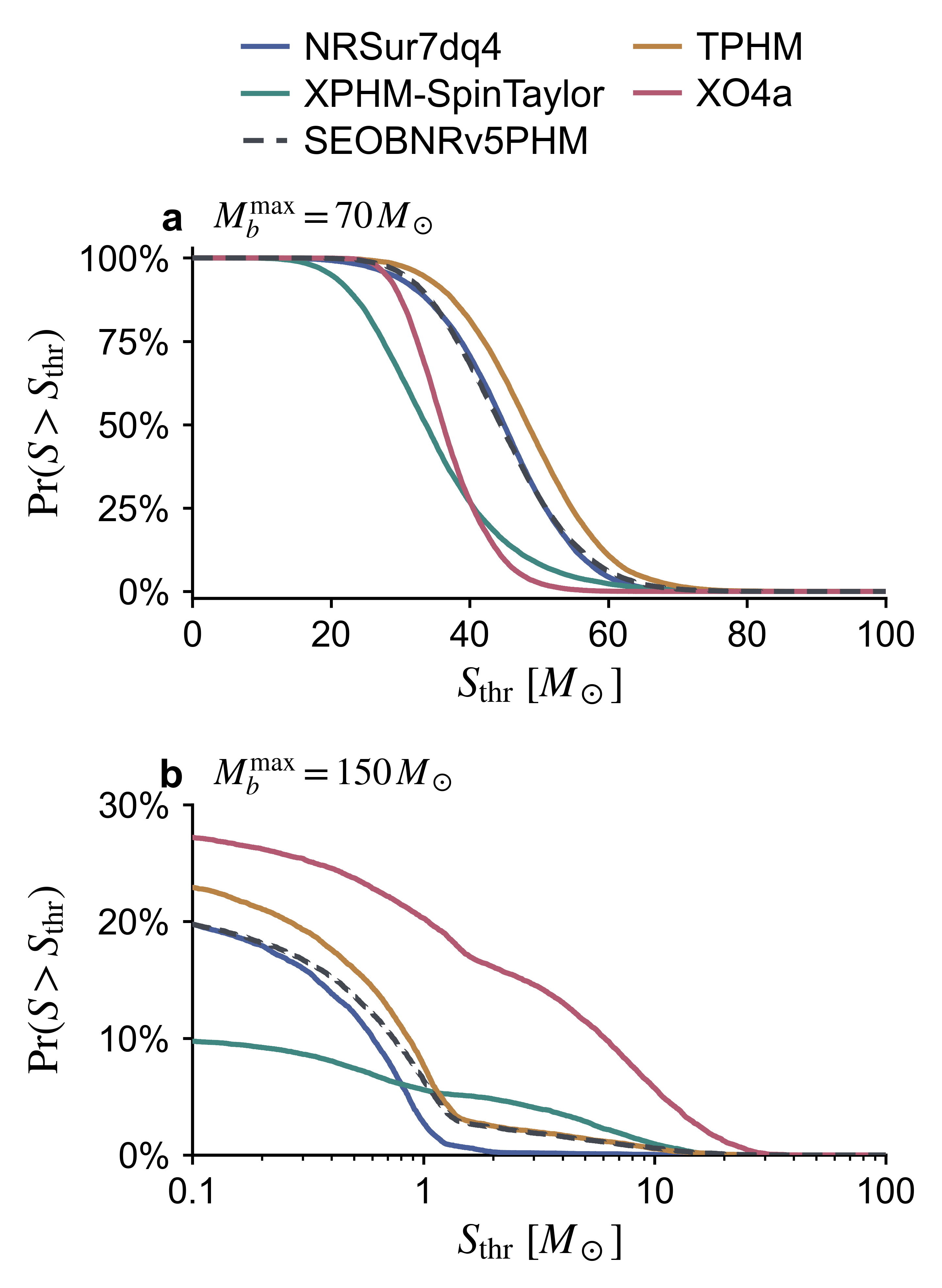}
    \caption{Posterior probabilities that the accretion bound for GW231123 exceeds a given threshold. The five waveform-specific posterior sets use NRSur7dq4, XPHM-SpinTaylor, SEOBNRv5PHM, TPHM, and XO4a. Both panels assume $k=3$ and a minimum birth-to-merger interval of $\Delta=50\,\mathrm{Myr}$. (a) uses a hard upper limit of $70\,M_\odot$ on each birth mass and a linear threshold axis. (b) uses $150\,M_\odot$ and a logarithmic threshold axis.}
    \label{fig:gw231123_fuel}
\end{figure}

\begin{figure}[!ht]
    \centering
    \includegraphics[width=\columnwidth]{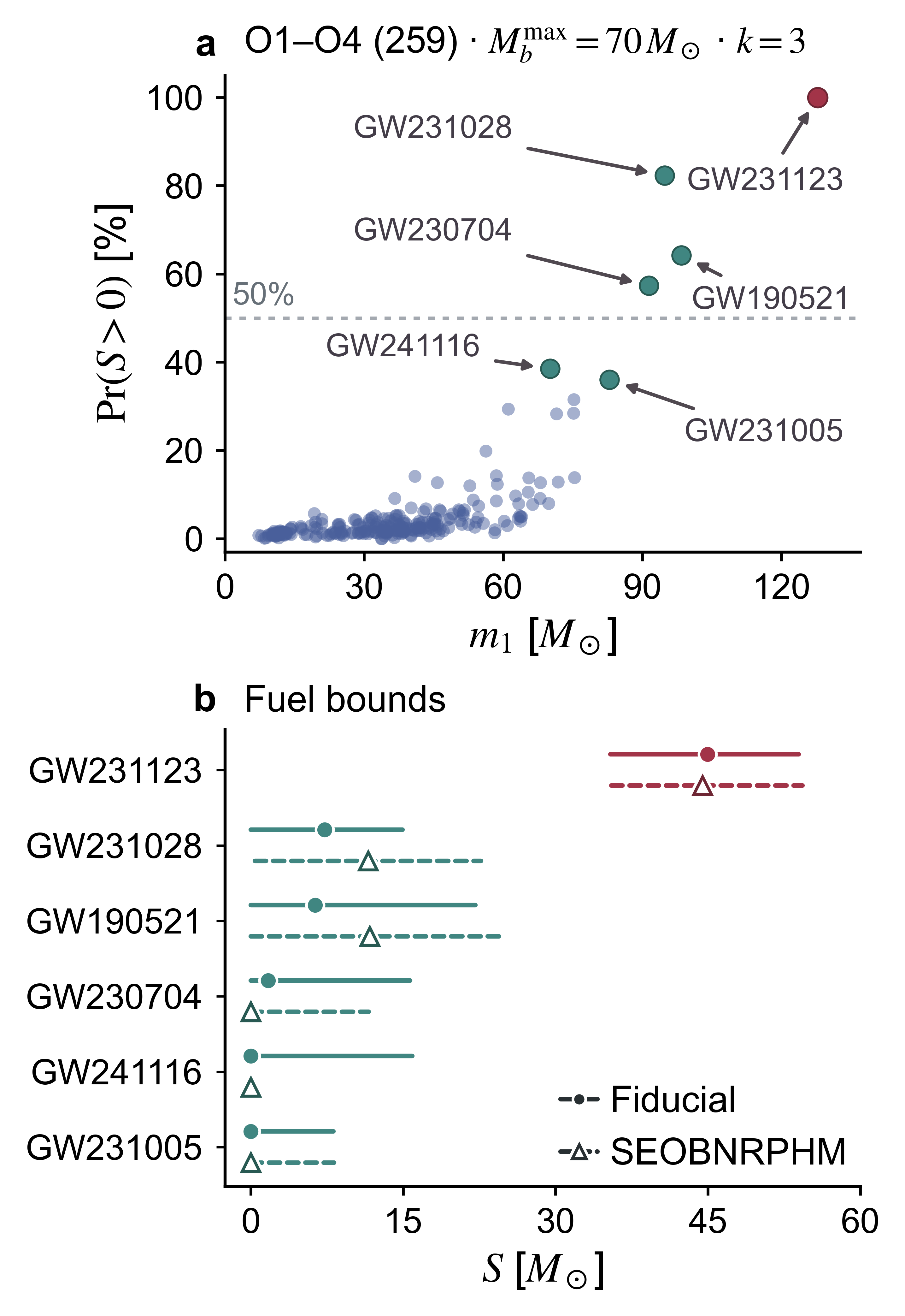}
    \caption{Accretion bounds for a birth mass limit of $70\,M_\odot$, a coupling parameter fixed at $k=3$, and a minimum birth-to-merger interval of $50\,\mathrm{Myr}$. (a) shows $\Pr(S>0)$ against the median source-frame primary mass for each of the 259 events, using the fiducial PE samples. The red point marks GW231123, and the green points mark the five other events with the highest probabilities. (b) gives the medians and central $68\%$ credible intervals of the lower bound on the accreted gas rest mass $S$, including samples with zero bounds. Circles and solid segments denote the fiducial PE releases. Triangles and dashed segments denote the alternative PE samples, obtained with SEOBNRv4PHM for GW190521 and SEOBNRv5PHM for the other five events.}
    \label{fig:catalog_fuel}
\end{figure}

A positive lower bound means that gas accretion must supply angular momentum beyond what the BHs could carry at birth, though the bound itself need not be attainable. A zero lower bound means that this angular momentum test does not require gas accretion. The inferred parameters of GW231123 depend on the waveform model~\cite{Bini2026GW231123Waveform}. We therefore use five waveform-specific posterior sets from the GWTC-4.1 release~\cite{LVK2026GWTC41PE}. Figure~\ref{fig:gw231123_fuel} shows the exceedance probabilities for GW231123. Figure~\ref{fig:catalog_fuel} places the event in the O1-O4 catalog and compares the bounds for six events using fiducial and alternative PE releases.

In our analysis of GW231123, all five waveform-specific posteriors give $\Pr(S>10\,M_\odot)>99.8\%$ when the birth mass limit is $70\,M_\odot$.
Raising the birth mass limit to $150\,M_\odot$ reduces the median accretion bound in the fiducial NRSur7dq4 posterior from about $45\,M_\odot$ to zero.
At that limit, the fiducial posterior still gives $\Pr(S>0)=21.5\%$.
The median bound falls because a higher birth mass limit allows the BHs to carry more angular momentum at birth, leaving less to be supplied by gas accretion.
At $150\,M_\odot$, the median bound is zero for all five waveform models.

Even with the larger birth mass limit, the probability of a substantial accretion bound varies across waveform models.
At $S_{\mathrm{thr}}=5\,M_\odot$ and a birth mass limit of $150\,M_\odot$, the exceedance probabilities are $0.11\%$ for NRSur7dq4, $1.40\%$ for TPHM, and $11.45\%$ for XO4a.
All three probabilities are far below those obtained at the same threshold with a birth mass limit of $70\,M_\odot$.
The spread in exceedance probabilities reflects differences in the masses and spins inferred from the same GW231123 signal. With only a few cycles in the detectors' sensitive band, NRSur7dq4 and XO4a fit the observed signal comparably well while favoring different masses and spins~\cite{Bini2026GW231123Waveform}.
NRSur7dq4 is a surrogate built directly from numerical relativity simulations~\cite{Varma2019NRSur7dq4}, whereas TPHM and XO4a model precession in the time and frequency domains, respectively~\cite{Estelles2022PhenomTPHM,Thompson2024PhenomXO4a}.
At a birth mass limit of $70\,M_\odot$, our calculations give median bounds of about $48\,M_\odot$ for TPHM and $36\,M_\odot$ for XO4a.
The larger median for TPHM is consistent with the more nearly equal component masses and higher secondary spin favored by that model.
At $150\,M_\odot$, the XO4a curve in Fig.~\ref{fig:gw231123_fuel} (b) falls off at larger thresholds than the TPHM curve.

To place GW231123 in the context of the full O1-O4 catalog, we adopt a common birth mass limit of $70\,M_\odot$.
In Fig.~\ref{fig:catalog_fuel}~(a), only four of the 259 events have $\Pr(S>0)>50\%$ in the fiducial analyses and thus have positive median bounds. These events have relatively high primary masses. For the same spin magnitude at merger, a more massive BH has more angular momentum, while the common birth mass limit caps the angular momentum that each BH could have carried at birth.

Figure~\ref{fig:catalog_fuel}~(b) compares the accretion bounds for the six events with the highest fiducial values of $\Pr(S>0)$. A high probability of a positive bound does not necessarily imply a large bound. For GW231123, the central $68\%$ credible interval for $S$ is approximately $35$ to $54\,M_\odot$ with the fiducial waveform, and the alternative waveform gives a similar median. The fiducial medians for GW231028 and GW190521 are much smaller, at about $7.3$ and $6.3\,M_\odot$, respectively. For GW241116 and GW231005, the fiducial medians are zero, although the credible intervals extend above zero. GW230704 illustrates how waveform choice can change whether the median is positive. Switching from IMRPhenomXPHM-SpinTaylor to SEOBNRv5PHM lowers $\Pr(S>0)$ from $57.3\%$ to $44.9\%$, so the median drops from about $1.7\,M_\odot$ to zero.

For GW231123, raising the birth mass limit from $70$ to $150\,M_\odot$ changes the median accretion bound more than switching between TPHM and XO4a at $70\,M_\odot$. The bounds identify binaries that require additional angular momentum from gas accretion under the assumed coupling scenario, but they do not enter the population likelihood.

\subsection{Population Constraints on Coupling and Accretion}
\label{sec:population_results}

The accretion bounds above set lower limits on the gas rest mass accreted by individual binaries under a fixed coupling scenario. The population analysis instead uses the joint distribution of merger masses, spin magnitudes, and redshifts to constrain the coupling parameter and the accretion fractions. To assess the impact of including O4, we use the same population model and priors for O1-O3 and O1-O4 and account for detection selection in both analyses as described in Sec.~\ref{sec:inference}.

\begin{figure}[!ht]
    \centering
    \includegraphics[width=\columnwidth]{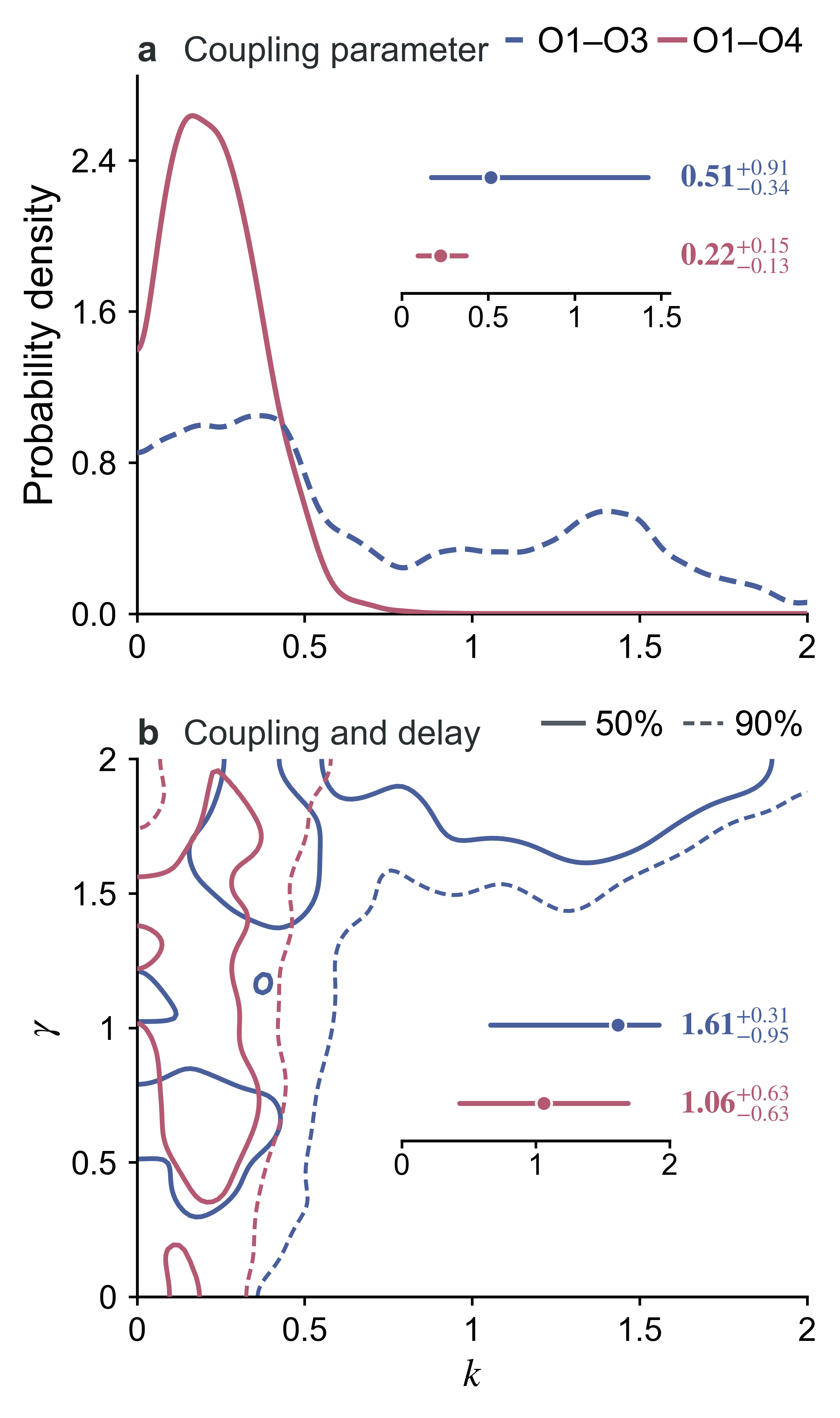}
    \caption{Posterior distributions of the coupling parameter $k$ and the delay index $\gamma$ for O1-O3 and O1-O4. Both analyses use the same population priors and allow gas accretion. (a) shows the marginal posterior density of $k$. (b) shows the $50\%$ (solid) and $90\%$ (dashed) joint credible contours for $k$ and $\gamma$. The points and horizontal segments in the two insets give the posterior medians and central $68\%$ credible intervals for $k$ and $\gamma$, respectively.}
    \label{fig:coupling}
\end{figure}

\begin{figure}[!ht]
    \centering
    \includegraphics[width=\columnwidth]{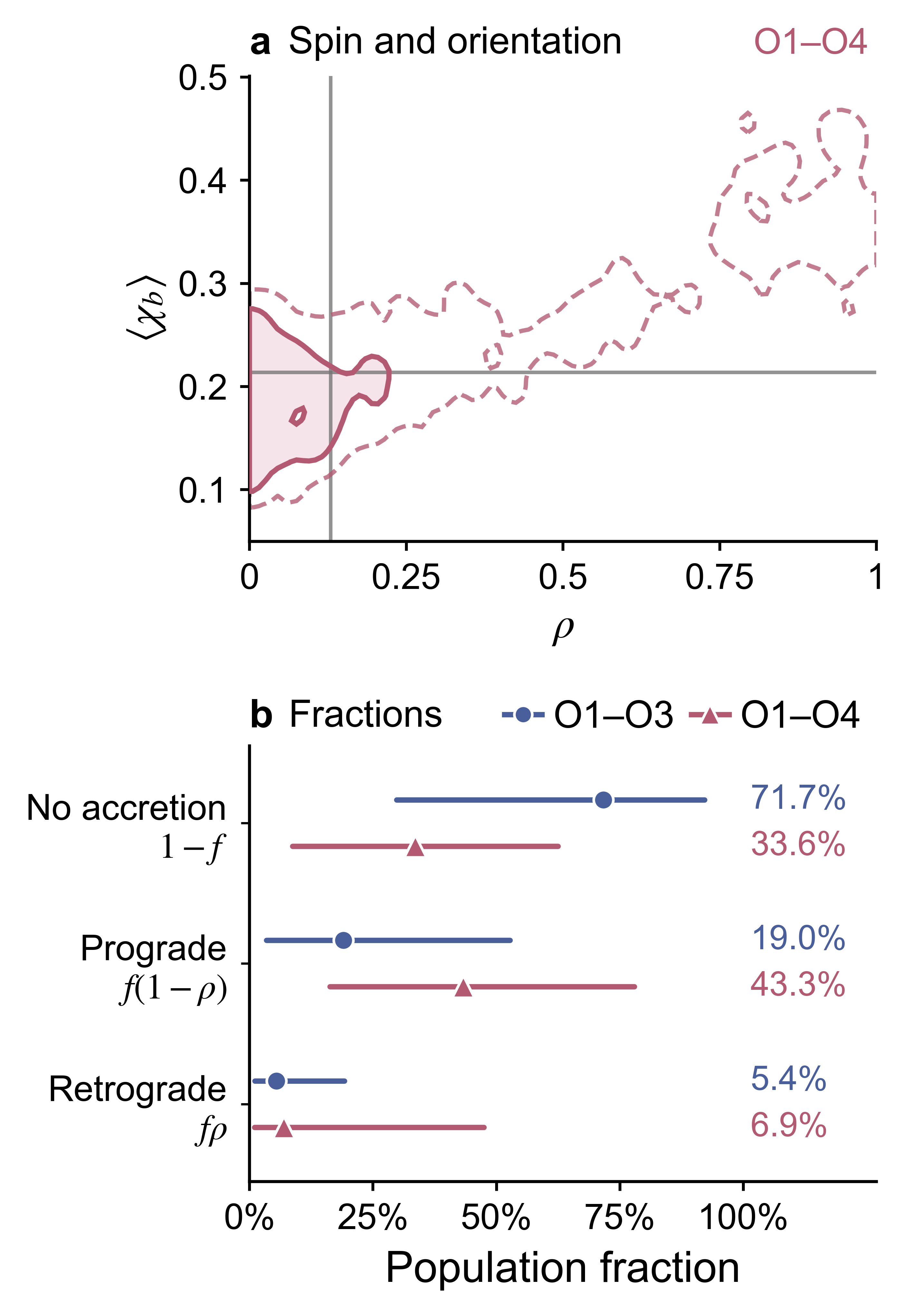}
    \caption{Birth spins and accretion fractions inferred from the catalogs. (a) shows the $50\%$ (solid) and $90\%$ (dashed) joint posterior contours for the initial retrograde probability $\rho$ within the accreting channel and the mean birth spin magnitude $\langle\chi_b\rangle$ for O1-O4. Gray lines mark the medians. (b) shows the fractions of all components before detection selection with no gas accretion, initial prograde accretion, and initial retrograde accretion, from top to bottom. Blue circles and red triangles mark the medians for O1-O3 and O1-O4, respectively, and the segments give the central $68\%$ credible intervals.}
    \label{fig:spin_channels}
\end{figure}

As shown in Fig.~\ref{fig:coupling}~(a), adding O4 suppresses the large-$k$ tail and lowers the one-sided $95\%$ posterior upper limit on $k$ from about $1.74$ to about $0.48$. The Monte Carlo standard errors from posterior sampling are about 0.08 for the O1-O3 upper limit and 0.015 for the O1-O4 upper limit. The posterior medians and central $68\%$ credible intervals shown in the inset are $0.51^{+0.91}_{-0.34}$ for O1-O3 and $0.22^{+0.15}_{-0.13}$ for O1-O4. With O4 included, the width of the central $68\%$ credible interval decreases from 1.25 to 0.28, a reduction of about $78\%$. At fixed angular momentum, stronger coupling produces more mass growth and spin dilution over the same interval between birth and merger. The tighter constraint therefore limits the changes in mass and spin attributable to cosmological coupling within the adopted population model.

The joint posterior in Fig.~\ref{fig:coupling}~(b) shows a weaker overall positive association between $k$ and $\gamma$ when O4 is included. A larger $\gamma$ favors shorter delays, so a larger $k$ can compensate for the shorter time available for cosmological mass growth. The posterior median of $\gamma$ shifts downward, while its central $68\%$ credible interval remains nearly the same width. In contrast, the central $68\%$ credible intervals for the birth mass slope $\alpha$ and the formation-rate index $\zeta$ narrow by about $61\%$ and $56\%$, respectively.

Although adding O4 improves several population constraints, different combinations of birth spins and initial accretion directions can still account for similar merger spins.
We summarize the truncated birth spin distribution $p_\chi$ in Eq.~\eqref{eq:birth_ratio_spin} by its mean magnitude,
\begin{equation}
    \langle\chi_b\rangle=\int \chi_b\,p_\chi(\chi_b)\,\mathrm{d}\chi_b.
\end{equation}
Figure~\ref{fig:spin_channels}~(a) shows the joint posterior for the mean birth spin magnitude and initial retrograde probability. For O1-O4, the posterior density is highest at low $\rho$, but the outer contour extends to larger $\rho$ at higher $\langle\chi_b\rangle$. Gas accretion initially reduces the spin magnitude of a BH whose spin is retrograde relative to the flow. A larger birth spin can partly offset this reduction.

The probability $\rho$ describes only the accreting channel. Figure~\ref{fig:spin_channels} (b) compares the population fractions before detection selection. The fractions of BH components are $1-f$ for no gas accretion, $f(1-\rho)$ for initial prograde accretion, and $f\rho$ for initial retrograde accretion. Adding O4 lowers the median fraction without gas accretion from $71.7\%$ to $33.6\%$ and raises the median initial prograde fraction from $19.0\%$ to $43.3\%$. The central $68\%$ credible interval for the initial retrograde fraction remains broad, spanning $1.0\%$ to $47.5\%$ for O1-O4. For each fraction, the intervals from the two analyses overlap.

The higher median initial prograde fraction with O4 does not establish that initial prograde accretion dominates the population. A positive lower bound on the accreted gas rest mass for an individual binary indicates that gas accretion is required under the assumed coupling scenario, but it does not determine the accreting fraction $f$. The population analysis instead infers $f$ and the initial retrograde probability $\rho$ from the distribution of merger masses, spin magnitudes, and redshifts. Adding O4 tightens the constraint on the coupling parameter, while the credible intervals for the population fractions remain broad.

\section{Discussion and Conclusions}
\label{sec:discussion}

In this work, we used the merger masses, spin magnitudes, and redshifts of BBHs to constrain cosmological coupling in a population model that allows gas accretion. After accounting for detection selection, the analysis of the 259 O1-O4 events gives a posterior median of $k=0.22$ and a central 68\% credible interval of $[0.09,0.37]$. Under the same population model and priors, adding O4 lowers the one-sided $95\%$ posterior upper limit on $k$ from about $1.74$ to about $0.48$. The merger catalog thus limits strong cosmological coupling even when gas accretion can contribute to BH growth.

Similar merger masses can result from different birth masses and growth histories, so the masses alone do not uniquely identify how the BHs grew. In our model, cosmological coupling increases the mass without directly changing spin angular momentum, whereas gas accretion changes both. The measured spin magnitudes therefore provide a check on whether a growth history can account for the angular momentum at merger. GW231123 illustrates this check under a fixed strong-coupling scenario with $k=3$ and a minimum birth-to-merger interval of $50\,\mathrm{Myr}$. Raising the birth mass limit for each component from $70$ to $150\,M_\odot$ reduces the median lower bound on the accreted gas rest mass from about $45\,M_\odot$ to zero for the fiducial waveform. The higher limit allows more angular momentum at birth, so the merger spins place a weaker requirement on gas accretion. This bound does not enter the population likelihood.

Spin measurements inform the population constraint on cosmological coupling. For the O1-O4 sample, we held the other sampled population parameters fixed and compared the likelihoods with and without event spin measurements. Both calculations retained spin-dependent detection selection. Increasing $k$ from $0.125$ to $0.75$ lowered the log likelihood by about $20.3$ with event spin measurements and by about $8.7$ without them. The population posterior still allows a larger initial retrograde probability $\rho$ at higher mean birth spin magnitudes, since a larger birth spin can partly offset the initial spin-down from gas accretion.

The accretion fractions remain poorly constrained and may be sensitive to which binaries are represented in the current catalog. A larger sample of BBH mergers from O5 could tighten these constraints and help test whether the accreting fraction varies with mass or redshift. The joint mass and spin distributions could also be used to test the adopted model against alternatives in which cosmological coupling directly changes spin angular momentum. For binaries observed by both space-based and ground-based detectors, inspiral measurements could improve the parameter estimates used in these analyses.

\begin{acknowledgments}
This work was supported by the National Key Research and Development Program of China (Grant No. 2023YFC2206702), the National Natural Science Foundation of China (Grants No. 125B2102, No. 12575072, and No. 12547101), and the Fundamental Research Funds for the Central Universities Project (Grant No. 2024IAIS-ZD009).
\end{acknowledgments}

\section*{Data Availability}
The LVK posterior samples and associated priors used in this study are publicly available. The O1-O3 data are from \href{https://doi.org/10.5281/zenodo.6513631}{GWTC-2.1 v2} and \href{https://doi.org/10.5281/zenodo.22685054}{GWTC-3 v3}~\cite{LVK2022GWTC21PE,LVK2026GWTC3PEv3}, and the O4 data are from \href{https://doi.org/10.5281/zenodo.20275769}{GWTC-4.1 v1} and GWTC-5.0 Stable Release 9 (\href{https://doi.org/10.5281/zenodo.20348005}{Part 1} and \href{https://doi.org/10.5281/zenodo.20348006}{Part 2})~\cite{LVK2026GWTC41PE,LVK2026GWTC5PEPartOne,LVK2026GWTC5PEPartTwo}. The alternative SEOBNRv4PHM posterior samples for GW190521 are available in the \href{https://dcc.ligo.org/LIGO-P2000158/public}{LVK event data release}. The injections used to account for selection effects are available in the \href{https://doi.org/10.5281/zenodo.19500052}{GWTC-5.0 cumulative search sensitivity release} for O1-O3 and the \href{https://doi.org/10.5281/zenodo.19500064}{O4a+O4b search sensitivity release} for O4~\cite{LVK2026GWTC5CumulativeSensitivity,LVK2026GWTC5O4Sensitivity}.

\bibliography{references}

\end{document}